\documentclass[11pt]{article}
\usepackage{amsmath}
\usepackage{amssymb}
\usepackage{xcolor}
\usepackage{mathtools}
\usepackage{chemformula}
\usepackage{geometry}
\usepackage{graphicx}
\usepackage{caption}
\usepackage[utf8]{inputenc}
\usepackage{booktabs}
\usepackage{algorithm}
\usepackage{algpseudocode}
\usepackage{scicite}
\usepackage{url}

\begin{document}

\title{\bf Workstation-scale optimal control algorithm for solid-state magnetic resonance}
\author{Jacob R. Lindale, Riddhiman Sarkar, and Bernd Reif\\
\textit{Bavarian NMR Center, Technical University of Munich, Germany}}
\date{}
\maketitle

\renewenvironment{abstract}
 {\small
  \begin{center}
  \bfseries \abstractname\vspace{-.5em}\vspace{0pt}
  \end{center}
  \list{}{%
    \setlength{\leftmargin}{0.5in}%
    \setlength{\rightmargin}{\leftmargin}%
  }%
  \item\relax}
 {\endlist}

\begin{abstract}
Optimal-control design of magnetization-transfer elements for solid-state NMR requires averaging the spin dynamics over an ensemble of parameters on the order of $10^5 - 10^6$, raising the computational cost to the level of high-performance computing. To remove this barrier we introduce HADES (Hybrid ADaptive Evolutionary Strategy), a stochastic optimizer that combines evolutionary-strategy directional-derivative estimates, adaptive-moment (ADAM) updates and a curvature-informed line search, packaged in our python-based SPINFORGE simulation package.. On a 16-core workstation, HADES matches the conjugate-gradient GRAPE implementation in SIMPSON on conventional grids, and in the highest optimization tier that was tested, which uses high-resolution coil field maps and variable chemical shifts, an optimization using the HADES algorithm overtook the progress of a 49 hour conjugate-gradient GRAPE optimization in only 64 seconds and completed the entire optimization in roughly 24 hours. We further demonstrate that use of higher resolution coil field maps in particular can yield correlation between theory and experiment with $R^2 \approx 0.96$ as we find that the sample distribution in MAS rotors deviates both from theory as well as is dynamic over the timescale of weeks.Together, these results make highly-accurate optimal-control design of magnetization transfer elements in solids accessible without supercomputing resources.
\end{abstract}

\section{Introduction}

Multidimensional NMR spectroscopy relies on transferring magnetization between nuclei in a controlled sequence of steps, with individual frequency dimensions encoded through the chemical shifts of different nuclei. Although the maximum field strengths of commercial spectrometers have only approximately doubled over the past four decades, multidimensional methods have dramatically expanded the complexity of systems that can be studied. This is particularly important in structural biology, where NMR provides atomic-resolution structural information under near-physiological conditions together with direct access to dynamics. Magic-angle spinning (MAS), in which the sample is rotated about $\beta_m \approx 54.7^\circ$ at rates now exceeding 160~kHz\cite{Pintacuda_JACS_160kHzMAS}, extends these capabilities to solids.

Each transfer step in a pulse sequence has an efficiency $\varepsilon$, and the detected signal is proportional to the product of the efficiencies of all steps. Given the intrinsic insensitivity of NMR, this limits the number of dimensions that can be used and lengthens acquisition times, which is prohibitive for unstable or scarce samples. For an isolated coupled spin pair $\varepsilon_{\max}=1$ can theoretically be achieved given sufficient evolution time, but in practice transfer is degraded by $B_0$ and $B_1$ inhomogeneity, by the distribution of dipolar couplings across a powder, and by hardware distortions such as phase transients. Optimal control has been used for decades to design elements that are robust to these effects including $B_1$ inhomogeneity in both the radial and axial directions as well as address finite rise-time effects of the coil\cite{Tosner_JMR_rfFields,Reif_SciAdv_CoilMap,Ernst_AngewChem_C7} and has enabled new classes of transfer elements, including sensitivity-enhanced schemes that transfer two orthogonal components simultaneously and gain up to a factor of $\sqrt{2}$ per indirect dimension\cite{Tosner_JACS_TROP, Linser_NatComm_recentOC}.

The robustness of an optimized element, however, can only be as good as the ensemble it was optimized over. In solids, this ensemble is large: the spin dynamics must be averaged over crystallite orientations, initial rotor positions and the rf field distribution of the coil, which can lead to ensemble sizes ranging from $10^4$ for coarse sampling to $10^6$ for refinement. The last of these is usually represented by a coarse grid over the nominal coil volume with uniform sample density, which conventionally uses 8 axially-sampled points\cite{Reif_SciAdv_CoilMap}. Despite considerable effort, experimental performance of optimal-control elements in solid-state NMR has fallen short of prediction\cite{Reif_SciAdv_CoilMap}. Since the spin Hamiltonian can be written exactly and its parameters are measurable or accurately computable, persistent disagreement points to systematic deficiencies in the computational model rather than in the theory.

In searching for these deficiencies, we measured the detected spin density of MAS samples as a function of rf amplitude directly by extended nutation experiments. We find that approximately 30\% of the detected spin density lies in low-rf regions that conventional coil grids do not represent, and that its distribution varies between samples and over time. Including this part of the sample in the NMR experiment requires coil grids roughly an order of magnitude finer than those commonly used. At the same time, the cost of conventional gradient-based optimization scales linearly with the size of this ensemble. To make such optimizations practical, we developed HADES, a stochastic optimizer that mini-batches the ensemble and uses only forward propagation so that memory is independent of simulation length. HADES is packaged in our python-based SPINFORGE simulation framework, which was developed to help address sources of discrepancy between experiment and theory including variations in the MAS rotor period, inclusion of finite rise-time effects of coils, and inclusion of remote protons. We show that HADES outperforms the conjugate-gradient GRAPE implementation in SIMPSON (v6) \cite{Nielsen_JMR_SIMPSON,Vosegaard_JMR_SIMPSONoc,Nielsen_JMRO_SIMPSONv6} on workstation-scale hardware. We also identify a separate, evaluation-stage source of disagreement: although optimization is correctly formulated on a reduced initial operator that isolates the desired pathway, predicting experimental observables requires propagating the complete connected initial spin density, including residual magnetization on auxiliary nuclei.

\section{Results and discussion}

\subsection{The detected spin density extends beyond the simulated coil volume}

In OC simulations, each coil element contributes to the objective function with a weight that should reflect the amount of sample it contains and the rf amplitude it experiences. These weights are rarely measured. To obtain them experimentally, we recorded direct-excitation nutation experiments on the $^1$H and $^{13}$C channels of a 0.7mm MAS solid-state NMR probe. The signal from a sample volume element at position $z$ along the coil axis is given by
\begin{equation}
	s(t, z) \propto \omega_1(z)\,\rho(z)\,\sin\!\big(\omega_1(z)\,t\big),
\end{equation}
where $\omega_1(z)$ is the nutation frequency averaged over the rotor-induced modulation at that position and $\rho(z)$ is the local sample density. The leading factor of $\omega_1(z)$ reflects reciprocity: the receive sensitivity of a volume element is proportional to the transmit field it experiences \cite{Tosner_JMR_rfFields}. Integrating over the coil axis and Fourier transforming gives
\begin{equation}
	s(\omega_1) \propto \omega_1\, \rho(\omega_1)\, \alpha(\omega_1) = \omega_1\,\tilde{\rho}(\omega_1),
\end{equation}
where $\alpha(\omega_1)$ is a shape factor accounting for the coil profile and $\tilde{\rho}(\omega_1)$ is the detected spin density per unit nutation frequency. $\tilde{\rho}(\omega_1)$ is exactly the set of coil-element weights required by the simulation.
\begin{figure}[htb]
	\centering
	\includegraphics[width=\textwidth]{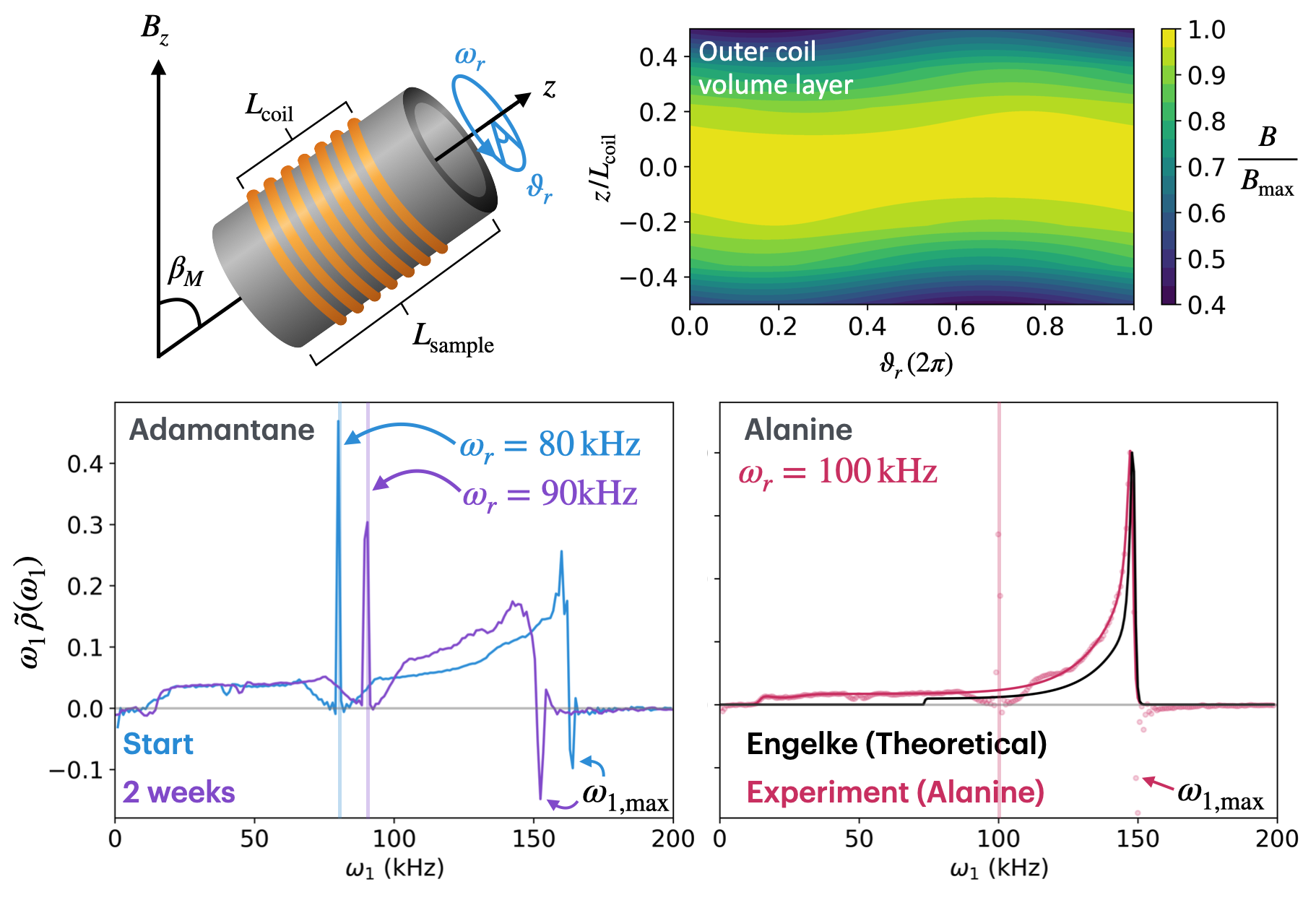}
	\caption{In a 0.7mm MAS rotor, the sample extends beyond the coil length, with the sample density at each position determining the relative sensitivity of the coil field map (upper right)\cite{Engelke_CMR_CoilMaps} . The detected spin density $\tilde\rho(\omega_1)$ can be extracted from $^1$H nutation experiments. Data are shown for adamantane (lower left) and U-$^{13}$C,$^{15}$N L-alanine (lower right) recorded using 0.7~mm rotors. Substantial density is observed below half of the maximum nutation frequency, extending down to $\sim$10\%, corresponding to sample in low-rf regions that is not accounted for normally. The sharp, positive features in all of the spectra when $\omega_1 = \omega_r$ arises from the interaction of the rotor-induced rf modulation with the transverse field, effectively generating a secondary axis of nutation.}
	\label{fig:nutation_density}
\end{figure}

Measurements on adamantane and on uniformly labelled L-alanine (Fig.~\ref{fig:nutation_density}) share a central feature: significant detected densityf down to roughly 10\% of the maximum nutation frequency, which in the adamantane sample accounts for approximately 30\% of the total observable signal. This density also lies outside the field range spanned by the 8-point coil grids typically used in SIMPSON optimal-control simulations\cite{Vosegaard_JMR_SIMPSONoc}, which extend only to the ends of the coil; elements optimized on such grids are therefore never asked to perform for nearly a third of the sample. This spin density is not easily accessible in multi-dimensional NMR experiments, as magnetization is likely dephased after a few RF pulses. Future work will aim to harness this region of the sample making using of OC control strategies.

The measurements also show that the sample density along the coil is neither uniform nor fixed. In alanine, the sharp high-frequency feature indicates sample packed evenly through the high-field region. In adamantane, by contrast, the density shows a depletion in the axial centre of the coil after two weeks of MAS. Radial voids are commonly observed after prolonged high-speed spinning, but this axial redistribution moves sample out of the most sensitive region of the coil. The practical conclusion is that $\tilde\rho(\omega_1)$ is sample- and history-dependent and should be measured rather than assumed. 

\subsection{The computational cost of a realistic ensemble}

The essential difference between optimal control in solids and liquids is the number of spatial degrees of freedom over which the dynamics must be averaged. If $N$ is the number of parameter combinations that a single molecule experiences (chemical-shift offsets, rf amplitudes; the typical set of parameters that would be present in a liquid-state NMR optimal control problem), then evaluating eq.~\eqref{eq:general_phi} in the solid state requires $M = N\times P\times Q$ propagations, where $P$ is the number of crystallite orientations and $Q$ the number of initial rotor positions. Representing the measured spin density with the 64-point coil grid gives $M \approx 4\times 10^5$ ($N = 4.8\times 10^3$ molecular/coil parameters, $P = 25$ crystallite orientations, and $Q = 3$ initial rotor positions). The cost of each conjugate-gradient GRAPE\cite{Glaser_JMR_GRAPE} iteration scales as roughly $2M$, since the gradient is computed over the complete ensemble, making the number of propagations that are averaged together on the order of $10^6$. Previous solid-state OC work has handled this by parallelizing over supercomputing clusters\cite{Tosner_CaCO_JMRO, Tosner_JACS_TROP, Linser_NatComm_recentOC}. Without a different optimization strategy, the improved coil model described above would remain impractical (Table~\ref{tab:propagation-counts}).

\begin{table}[!t]
  \centering
  \caption{Propagation counts for GRAPE-based gradient ascent and HADES. The propagations per evaluation for both methods only assume one step of the parameter vector is taken per iteration to normalize between search methods, and assume that a 3 $\times$ 3 chemical shift grid are used. * indicates quantities that are varied during mini-batching.}
  \label{tab:propagation-counts}
  \begin{tabular}{@{}lrrrr@{}}
   \toprule
    & \multicolumn{2}{c}{GRAPE} & \multicolumn{2}{c}{HADES} \\
    \cmidrule(lr){2-3}\cmidrule(l){4-5}
    Quantity sampled per iteration                           & 8-point  & 64-point    & 8-point & 64-point \\
    \midrule
    Axial grid points                   & 8        & 64          & 8       & 32       \\
    Radial cross sections              & 3        & 3           & 1       & 1        \\
    2D chemical-shift grid size          & 9 & 9 & *1      & *1        \\
    \midrule
    Molecular and coil combinations, $N$
                                       & 216      & $1{,}728$   & 8       & 32       \\
    Crystallite orientations, $P$      & 25       & 25          & 25      & 25       \\
    Initial rotor positions, $Q$       & 3        & 3           & *1       & *1        \\
    \midrule
    Propagations per evaluation, $M$        & $16{,}200$  & $129{,}600$   & 200    & 800        \\
    Propagations per iteration         & $48{,}600$ & $388{,}800$ & 600  & 2400        \\
    \bottomrule
  \end{tabular}
\end{table}
\subsection{SPINFORGE simulation package}
SPINFORGE is written in Python, with the computationally intensive routines compiled just-in-time using Numba, so that users obtain compiled performance without handling compilation themselves. Crystallite orientations are generated with the REPULSION algorithm\cite{Nielsen_JMR_REPULSION}, which is integrated into the package. The Engelke equations for the field of a finite-pitch solenoid\cite{Engelke_CMR_CoilMaps}, previously implemented in MATLAB\cite{Tosner_JMR_rfFields}, were translated to Python and extended to support both uniform and adaptive sampling along the coil axis. All spin-Hamiltonian matrices are computed before propagation, so the propagation routine evaluates only matrix exponentials, using a diagonalization-free Taylor-series routine\cite{Kuprov_JMR_DiagonalizationFree}. Propagator generators are second-order Lie generators, corresponding to a quadratic approximation to the integral of the equation of motion\cite{Kuprov_JMR_Lie}. Routines are provided to convert ORCA\cite{Nesse_CompMolSci_ORCA} DFT output into SPINFORGE spin systems, including dipolar couplings and chemical-shift anisotropies. SPINFORGE is available at \cite{spinforge}.
\subsection{The HADES optimization algorithm}
HADES (Hybrid ADaptive Evolutionary Strategy) addresses the computational cost of optimizing solid-state NMR pulse sequence elements. It combines stochastic directional probing inspired by evolutionary strategies (ES)\cite{Warren_HealthcareInstrumentation_ES,Veglia_PNASNexus_ESAI}  with ADAM updates\cite{Ba_arXiv_ADAM} and an integer line search whose base step size is adjusted using directional curvature. 

Each iteration evaluates the objective on a mini-batch $\mathcal B_k$ of the ensemble. We hold the coil-field samples fixed and draw a new initial rotor phase $\vartheta_r$ and, when chemical shifts are varied, one new set of nuclear chemical shifts at the start of each block of $L_{\mathrm{batch}}$ iterations. The size of the mini-batch, $L_{\mathrm{batch}}$, is dependent on the particular optimization problem being explored, such as the sensitivity of the target function to chemical shift variation over the desired range, but we have found $L_{\mathrm{batch}} \approx 15$ works well with the system that we examined here. We use the larger of the number of coil-field samples needed to occupy all computational cores and the number of samples in one half of the outer layer of the coil-field map. In the example considered here, the outer layer, where rotor-induced modulation is strongest, provided a sufficient proxy for performance over the full coil volume. Sampling the initial rotor phase allows us to use one half of the outer layer because the two halves differ only in the phase of the rotor-induced modulation. To monitor convergence, we periodically evaluate the current controls at the center of the chemical-shift grid, using three equally spaced initial rotor phases and one axial half of the coil volume. In the example from the preceding section, the mini-batch calculation uses approximately $10^3$ propagations, compared with approximately $10^6$ for the conventional calculation.

\begin{figure}[!htb]
    \centering
    \includegraphics[width=\textwidth]{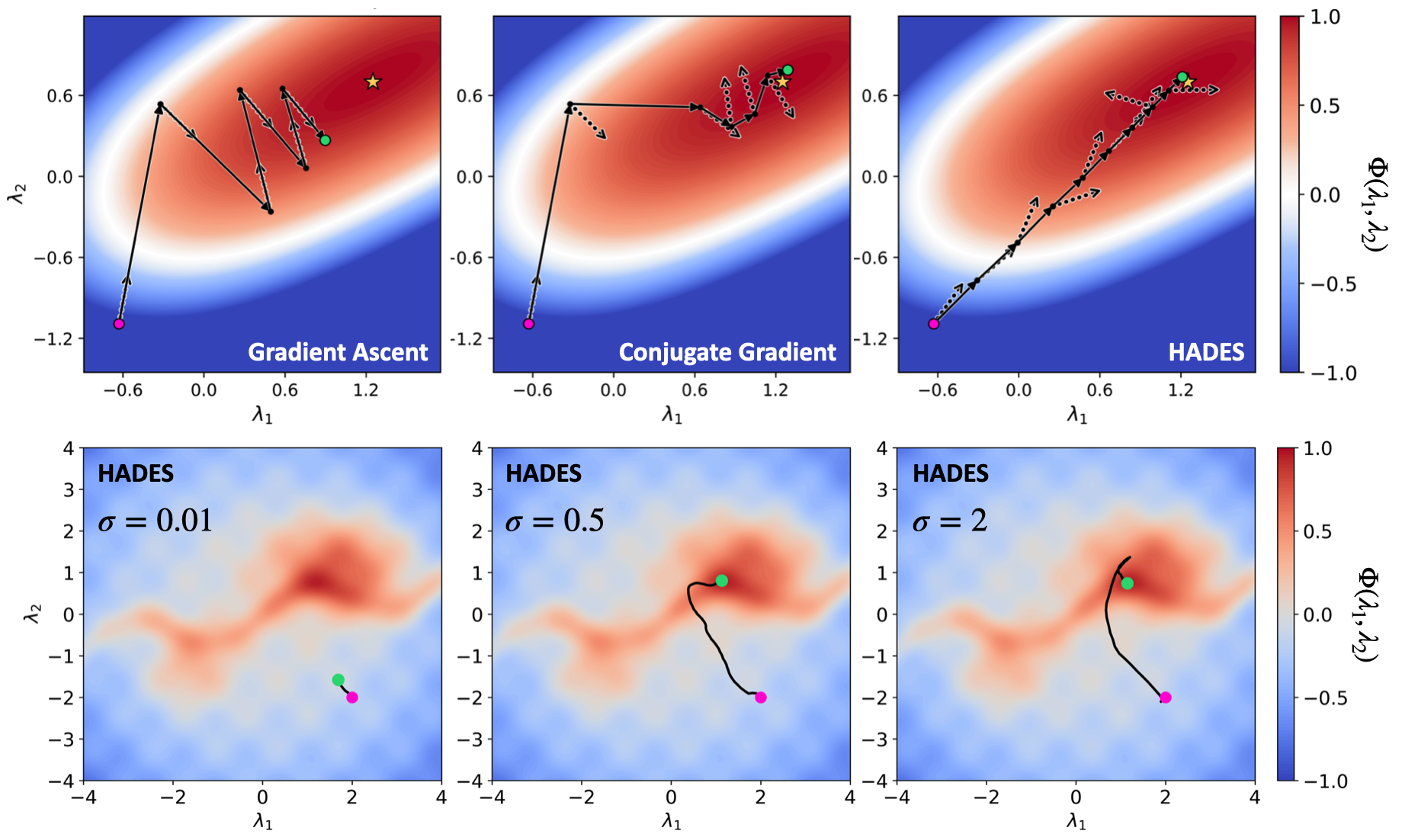}
    \caption{Comparison of common gradient-based optimization methods with HADES. (Top) Comparison of gradient/sampling direction with the step direction of the algorithm. While gradient ascent oscillates back and forth in a potential, conjugate gradient methods correct this by stepping along a similar momentum (by keeping an exponential moving average of the gradient history). In HADES, even though the sampling directions are randomly sampled, the ADAM algorithm combines to make a robust ascent towards the maximum. (Lower) HADES can operate in either a manner similar to gradient-ascent by setting $\sigma$ to a small value relative to the structure of the target function or can be tuned to be insensitive to local structure and still find global optima, which both gradient ascent and conjugate gradient methods cannot overcome. Even when $\sigma$ is set to a value much larger than the structure of the space, the HADES algorithm can still reliably find the global maximum.}
    \label{fig:hades_toy}
\end{figure}

At iteration $k$, we draw an isotropic Gaussian vector on a randomly selected subset containing $20\%$ of the control coordinates, set the remaining entries to zero, and normalize it to obtain a unit direction $\mathbf d_k$. While ES methods would search over a set of $\mathbf{d}_k$ and choose the best one, with this method, each search direction is accumulated to inform the optimizer on the ascent direction. To do this, we estimate the first and second directional derivatives of the mini-batch objective $\Phi$ by central differences,
\begin{subequations}\label{eq:hades-differences}
\begin{align}
g_d &=
\frac{\Phi(\boldsymbol\theta_k+\sigma\mathbf d_k)
      -\Phi(\boldsymbol\theta_k-\sigma\mathbf d_k)}
     {2\sigma},\\
h_d &=
\frac{\Phi(\boldsymbol\theta_k+\sigma\mathbf d_k)
      -2\Phi(\boldsymbol\theta_k)
      +\Phi(\boldsymbol\theta_k-\sigma\mathbf d_k)}
     {\sigma^2}.
\end{align}
\end{subequations}
When the batch is retained, we reuse the objective value cached at the end of the preceding iteration, so the two derivative estimates require only two new objective evaluations. When the batch is refreshed, we also evaluate $\Phi(\boldsymbol\theta_k)$ so that all three values in the curvature estimate use the same ensemble samples. The probe displacement $\sigma$ sets the scale over which these differences are taken. Larger displacements can help the optimizer move past small-scale features of the objective, while smaller displacements support local refinement (Fig.~\ref{fig:hades_toy}). The scalar $g_d$ defines the stochastic gradient estimate $\mathbf g_k=g_d\mathbf d_k$.

We accumulate the first and second moments of the stochastic gradient estimate using the ADAM recursions:
\begin{subequations}\label{eq:hades-adam}
\begin{align}
\mathbf m_k &= \beta_1\mathbf m_{k-1}+(1-\beta_1)\mathbf g_k,
& \hat{\mathbf m}_k &= \frac{\mathbf m_k}{1-\beta_1^k},\\
\mathbf v_k &= \beta_2\mathbf v_{k-1}+(1-\beta_2)(\mathbf g_k\odot\mathbf g_k),
& \hat{\mathbf v}_k &= \frac{\mathbf v_k}{1-\beta_2^k}.
\end{align}
\end{subequations}
Here $\odot$ denotes the Hadamard product, and $\mathbf m_0=\mathbf v_0=\mathbf 0$.  The momentum, $\hat{\mathbf{m}}_k$, carries information from previous probes, and the second moment scales the update separately for each control. The $\beta_1$ and $\beta_2$ parameters are the learning rates for these two quantities.

Let $\alpha_k$ be the base step size entering iteration $k$, and let $\alpha_k^{+}$ be its value after the controller runs. On iterations other than the first iteration of a given mini-batch, the controller computes the signed step-scale proxy
\begin{equation}\label{eq:hades-controller}
R_k =
\frac{\alpha_k h_d}
     {\left\|\sqrt{\hat{\mathbf v}_k}\odot\mathbf d_k\right\|_2+\epsilon}
\end{equation}
and updates the exponential moving average (ema) as $R_{\mathrm{ema}}\gets\beta_1 R_{\mathrm{ema}}+(1-\beta_1)R_k$, matched to the learning rate of the momentum. If the previous average is zero, the controller sets $R_{\mathrm{ema}}\gets R_k$ directly. After warmup, which we have set to be 1 mini-batch long, when $R_{\mathrm{ema}}<-R_{\min}$, the controller steers $|R_{\mathrm{ema}}|$ toward $R_{\mathrm{target}}=0.5$ by setting $\alpha_k^{+}=\alpha_k\exp(\eta p_k)$, where
\begin{equation}
p_k =
\operatorname{clip}\!\left(
\log\frac{R_{\mathrm{target}}}{|R_{\mathrm{ema}}|},
-p_{\mathrm{down}},p_{\mathrm{up}}
\right),
\end{equation}
and $\eta \, (= 0.1)$ adjusts the sensitivity of the controller. The clipping bounds limit the decrease or increase from this logarithmic update. When $R_{\mathrm{ema}}>R_{\min}$ after warmup, the controller sets $\alpha_k^{+}=0.95\,\alpha_k$. During warmup, on the first iteration of a new mini-batch, and when $|R_{\mathrm{ema}}|\le R_{\min}$, the step size remains $\alpha_k^{+}=\alpha_k$. The resulting value is carried into the next iteration as $\alpha_{k+1}=\alpha_k^{+}$.
The line search tests successive integer multipliers $b=1,\ldots,B_{\max}$ along the ADAM update direction, using the current mini-batch throughout. It stops at the first trial that fails to improve on the preceding objective value and accepts the last improving trial. If the first trial fails to improve on the current controls, we set the accepted multiplier to $b_k=0$. The resulting update is
\begin{equation}
\boldsymbol\theta_{k+1}
=
\boldsymbol\theta_k
+
b_k\,\alpha_k^{+}
\frac{\hat{\mathbf m}_k}{\sqrt{\hat{\mathbf v}_k}+\epsilon},
\end{equation}
with element-wise square root and division. Algorithm~\ref{alg:hades} summarizes the iteration.
\begin{algorithm}[!htb]
\caption{HADES optimization}
\label{alg:hades}
\begin{algorithmic}[1]
\Require Initial controls $\boldsymbol\theta_1$, step size $\alpha_1$, batch length $L_{\mathrm{batch}}$, and iteration limit $K$
\State Initialize the ADAM moments and controller average to zero
\For{$k=1,\ldots,K$}
    \If{$(k-1)\bmod L_{\mathrm{batch}}=0$}
        \State Draw the rotor phase and any varied chemical shifts for $\mathcal B_k$
        \State Evaluate $\Phi(\boldsymbol\theta_k)$
    \Else
        \State Reuse the previous batch $\mathcal{B}_{k-1}$ and cached objective value
    \EndIf
    \State Draw a Gaussian unit direction $\mathbf d_k$ on a random $20\%$ subset of controls
    \State Estimate $g_d$ and $h_d$ on $\mathcal B_k$ using Eq.~\eqref{eq:hades-differences}
    \State Update the ADAM moments using $\mathbf g_k=g_d\mathbf d_k$ in Eq.~\eqref{eq:hades-adam}
    \State Compute $\alpha_k^{+}$ using the step-size controller
    \State Form the step $\mathbf s_k\gets\alpha_k^{+}\hat{\mathbf m}_k/(\sqrt{\hat{\mathbf v}_k}+\epsilon)$
    \State Test $\boldsymbol\theta_k+b\mathbf s_k$ on $\mathcal B_k$ for $b=1,\ldots,B_{\max}$, stopping at the first non-improving trial
    \State Accept the last improving trial as $\boldsymbol\theta_{k+1}$, or retain $\boldsymbol\theta_k$ if none improved
    \State Cache $\Phi(\boldsymbol\theta_{k+1})$ and set $\alpha_{k+1}\gets\alpha_k^{+}$
    \If{a scheduled convergence check meets the stopping criterion}
        \State \Return $\boldsymbol\theta_{k+1}$
    \EndIf
\EndFor
\State \Return $\boldsymbol\theta_{K+1}$
\end{algorithmic}
\end{algorithm}
Conveniently, this method can operate continuously between the gradient-ascent, which excel at refinement but struggle to find global optima, and evolutionary strategy, which overcomes local optima but struggles to converge (Fig. \ref{fig:hades_toy}).  In a model system, we find that the HADES algorithm can be tuned to operate in a gradient ascent limit by restricting $\sigma$ to be small, as well as find that even when it is set to be larger than the structure in the space, that the algorithm can find global maxima.

\paragraph{Forward-only propagation.}
HADES requires only forward propagation of the initial operators. Each step propagator is computed, applied, and discarded, so no propagators need to be stored for a backward (adjoint) pass. Memory use is therefore independent of the number of time steps, and models for which gradients are unavailable or expensive can be optimized without modification.

\subsection{Benchmark against conjugate-gradient GRAPE}

\begin{figure}[!ht]
	\centering
	\includegraphics[width=0.5\textwidth]{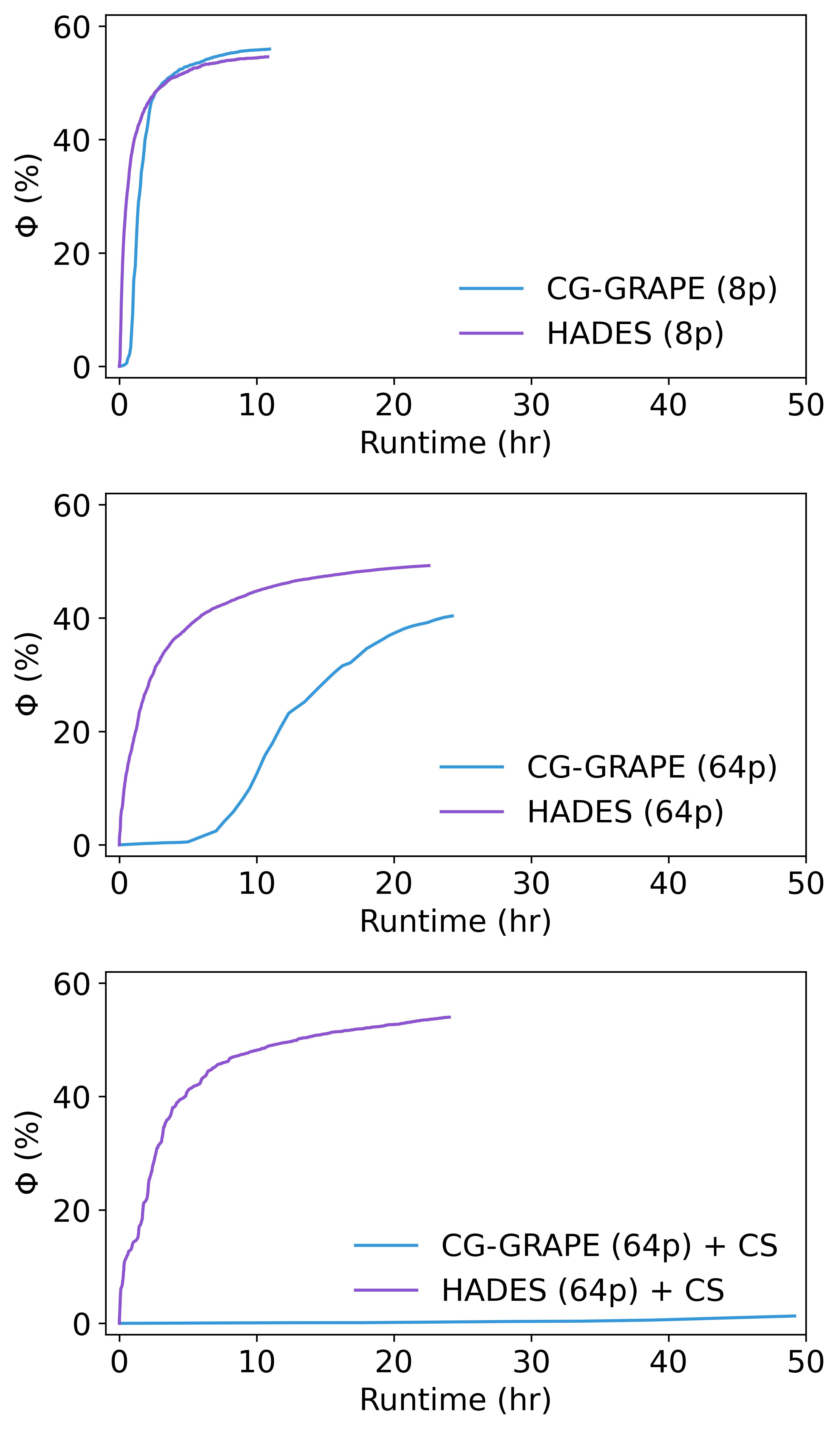}
	\caption{Comparison of conjugate-gradient (CG) GRAPE as implemented in SIMPSON (blue) and HADES as implemented in SPINFORGE (purple) on 16 cores, for a $T = 120~\mu$s $\hat M_z \to \hat C_x$ transfer without chemical-shift variation. On the 8-point grid, which extends to the ends of the coil, both methods reach nearly identical $\Phi$ on a similar timescale. On the 64-point adaptive grid, which extends beyond the coil to $\sim$5\% of the maximum rf field, HADES reaches the same $\Phi$ in roughly 20\% of the time required by CG-GRAPE. Inclusion of chemical shift (CS) variations in the optimization produces significant slow-down in the CG-GRAPE performance, whereas the performance of the HADES algorithm is essentially unchanged.}
	\label{fig:methods_comparison}
\end{figure}

We compared HADES, implemented in our SPINFORGE package, with the conjugate-gradient GRAPE implementation in SIMPSON\cite{Nielsen_JMR_SIMPSON,Vosegaard_JMR_SIMPSONoc,Nielsen_JMRO_SIMPSONv6}, the most widely used simulation suite for solid-state NMR (Fig.~\ref{fig:methods_comparison}). Both used identical coil and crystallite maps and optimized a $T = 120~\mu$s $\hat M_z \to \hat C_x$ transfer ($\hat M_z = \hat{H}_{1z}+\hat{H}_{2z}+\hat{H}_{3z}$) in the four-spin methyl system of L-alanine at $\omega_r/2\pi = 100$~kHz, with control points every 0.5~$\mu$s, which we found necessary to stabilize the solution at this spinning frequency. All benchmarks were run parallelizing over the 16 cores of the workstation used for benchmarking.

On the conventional 8-point coil grid, the two methods reach nearly identical $\Phi$ at a similar rate, showing that the stochastic search of HADES does not compromise the quality of the solution. On the 64-point adaptive grid that represents the measured spin density, HADES reaches the same $\Phi$ in roughly one fifth of the wall-clock time required by CG-GRAPE, with the advantage growing further when chemical-shift robustness is required. In HADES, chemical shift variation is included in the mini-batches with negligible effect on run time. In CG-GRAPE every point of the offset grid is computed for each step, exponentially slowing down the calculation time. For instance, over the 49 hours that the CG-GRAPE optimization was allowed to run, the HADES algorithm was able to produce a shape that exceeded the CG-GRAPE performance in only 2 iterations, totalling 64 seconds of computation time. Furthermore, as a 9-point chemical shift grid was chosen for these optimizations, because the HADES algorithm constantly updates the chemical shift point in the grid that it is optimizing, the solution ends up being continuous in between the grid-points, with the nearly the entire region that was optimized having less than 1\% variation from the maximum within the region of sampled points (Fig. \ref{fig:validation}A). However, recent reports \cite{Linser_NatComm_recentOC} showed that for some problems that larger, $5 \times 5$ chemical shift grids are sometimes required, which would further slowing the CG-GRAPE optimization routine, and for the case of the 64-point coil map, would increase the number of propagations per iteration of the CG-GRAPE to (assuming only one step per iteration) over $10^6$.
\subsection{Representing the full spin density in simulations}

We used the measured profiles to correct the field profile calculated from the Engelke equations for a finite-pitch solenoid\cite{Engelke_CMR_CoilMaps}, which include the rotor-induced rf modulations arising from the coil pitch\cite{Reif_SciAdv_CoilMap}. To cover the observed dynamic range, we increased the sampling along the coil axis from 8 to 64 elements and sampled adaptively, so that the coil-element weights follow the experimentally determined density directly.

To assess the effect on predictive accuracy, we optimized 17 transfer elements for the transfer of longitudinal magnetization from the three methyl protons, $\hat M_z$, to transverse magnetization of arbitrary phase on the methyl carbon, $\hat C^+$, in U-$^{13}$C,$^{15}$N L-alanine at $\omega_r/2\pi = 100$~kHz. Starting from longitudinal magnetization avoids additional pulses that could act cooperatively with the transfer element, and allowing an arbitrary final phase permits a phase-sensitive comparison with experiment. The shapes were restricted to vary slowly compared with the coil rise time ($\tau_c < 1~\mu$s), which limits the impact of phase transients, and propagation used second-order Lie generators for accurate integration of the piecewise-varying Hamiltonian\cite{Kuprov_JMR_Lie}. There were control points placed every 6 $\mu$s and the shape was interpolated between these points using a sine-wave, which guarantees that the slope and function value at each control point is continuous. The contact time was restricted to $T = 246~\mu$s to limit the involvement of distant nuclei while still being on the order of the dipolar evolution time for the methyl HC pair ($d_{HC} \approx -7.8$ kHz). The elements were optimized to maximize
\begin{equation}
\Phi = \sum_{j=1}^{M} w_j \,\big\langle \hat{C}^+ \big\vert \hat{V}_j\hat{M}_z\hat{V}_j^\dagger\big\rangle,
\label{eq:general_phi}
\end{equation}
where $\hat V_j$ is the total propagator, $j$ indexes crystallite orientation, rotor phase and coil position, and $w_j$ is the corresponding weight.

\begin{figure}[!ht]
	\centering
	\includegraphics[width=\textwidth]{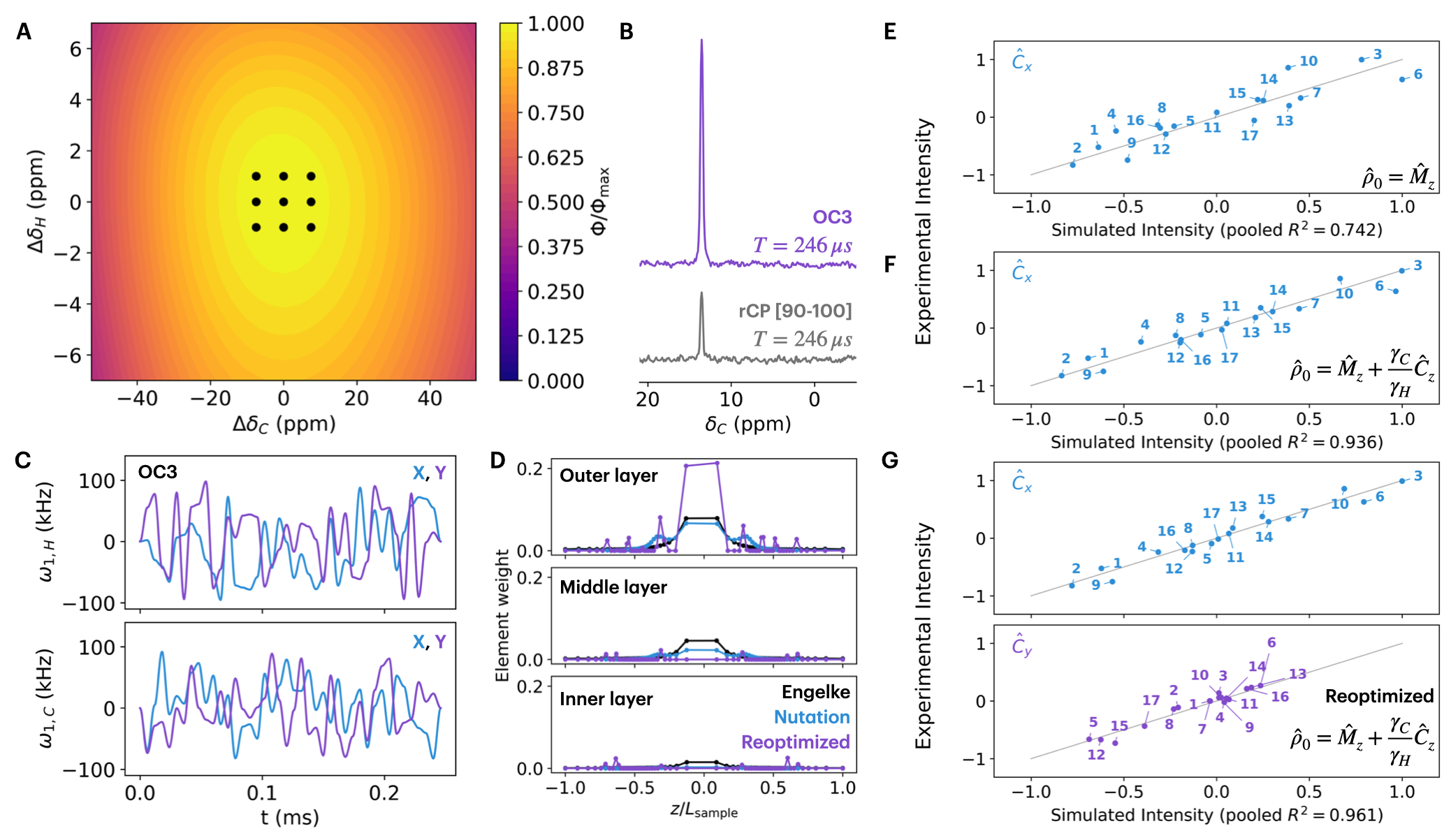}
	\caption{Validation of OC shapes produced by the HADES algorithm.  (A) Variation of the shape performance over the optimized chemical shift space, where the sampled chemical shift points are indicated by black dots. Despite optimizing on a sparse grid, the HADES algorithm generates a solution that is robust to conditions between sampled grid-points as well. (B) Magnetization transfer spectrum from shape OC3 on alanine, transferring magnetization from the methyl $^1 \mathrm{H}_{\beta}$ $\rightarrow$ $\mathrm{C}_{\beta}$, showing a signal gain of approximately 3-fold.(C)The OC3 shape, which varies with control points every 6 $\mu$s and is interpolated between points using a sine-wave to mitigate finite coil rise-time effects. (D, E) Correlation between simulated and experimental transfer for 17 optimal-control elements (each shape indicated by the corresponding number) under different computational models using a 64-point adaptively sampled coil field map with three radial layers. The axial weights were adjusted to match the nutation experiment in Fig. \ref{fig:nutation_density}. Evaluating on the full connected initial density (including residual $^{13}$C magnetization) improves the correlation.  Reoptimizing the spin density to improve the correlation between theory and experiment produces a pooled $R^2 \approx 0.96$, indicating high fidelity between the theoretical framework and the experimental results in both the magnitude and phase of the resulting magneitzation.  Reoptimization produces coil weights that are skewed to the outer layer of the rotor. Blue: $\hat M_z \to \hat C_x$; purple: $\hat M_z \to \hat C_y$. All simulations use a coil rise time $\tau_c = 0.4~\mu$s.}
	\label{fig:validation}
\end{figure}

This set of elements was designed to intentially have a dyanmic range over transfer efficiencies so to provide a more robust estimate of the predictive power of these optimizations, with the best-performing shape (OC3) producing a signal-to-noise ratio of $\approx 67$ (Fig.~\ref{fig:validation}B,C).  A significant improvement in the correlation between theory and experiment came from taking care of the initial state of the system that was used for evaluation. Eq.~\eqref{eq:general_phi} optimizes the overlap between the propagated $\hat M_z$ and $\hat C^+$, isolating the desired pathway. The experiment, however, starts from the full equilibrium density, which also contains $^{13}$C magnetization that is partially converted to the observed transverse component. When this residual carbon magnetization is included in the evaluation, the correlation between simulation and experiment increases markedly (Fig.~\ref{fig:validation}E).  Correlation between experiment and theory can be further improved by back-calculating the sample density by adjusting the weights of each coil map element and maximizing the correlation between theory and experiment. This reoptimization shows that sample is redistributed from the inner portion of the rotor, seen by a decrease in the weights for the inner portion of the coil map.

Experimental transfer efficiencies were compared to the theoretical efficiencies using the Engelke spin density map to generate (Fig.~\ref{fig:validation}E) ($R^2$=0.742). We then measured the density distribution directly by analyzing experimental RF nutation profiles. This resulted in a revised spin density profile along the coil axis (refered to as “nutation” in panel (Fig.~\ref{fig:validation}D) used to calculate corrected transfer efficiencies (Fig.~\ref{fig:validation}F) . Finally, the spin density profile has optimized to yield a better correlation between experimental and simulated transfer efficiencies (refered to as “reoptimized” in Fig.~\ref{fig:validation}D). Again, the updated spin density profile has been used to calculate theoretical transfer efficiencies for each individual shape in Fig.~\ref{fig:validation}G, with the correlation coefficient increases with each correction. The final spin density map (Fig.~\ref{fig:validation}D) suggests that the sample void in the center of the of rotor has been underestimated in the previous iterations, as there is effectively no weight given to the inner coil elements of the middle and inner-most radial layer.

We have demonstrated that the sample density not only varies between samples but also over the timescales that are pertinent for biomolecular NMR experiments (weeks). Thus, it would be desireable to design shapes that generate uniform excitaiton over the coil instead of weighting the response based on the sensitivity of each coil field map element, so that performance stability is accounted for as the sample undergoes further sedimentation. These higher-sampling grids can be used in future studies to design elements that can take advantage of the significant portion of the sample density sitting outside the coil, which accounts for a non-negligible fraction of the senstivity of these experiments.

\section{Conclusions}
Here, we have introduced the HADES optimization algorithm, which hybridizes inexpensive evolutionary-strategy based stochastic search algorithms with the adaptive-momentum (ADAM) optimizer. With a combination of parameter mini-batching, fractional parameter sampling, and a curvature-aware step-size controller, HADES matches SIMPSON's CG-GRAPE on conventional coil field map grids and outperforms it on higher-tier grids on a single 16-core workstation. Its cost is nearly insensitive to the addition of chemical-shift variation, where conventional methods experience exponentially-longer computation times. We further show that, while optimization is correctly formulated on a reduced initial operator, quantitative comparison with experiment requires evaluating the complete connected initial density, including residual magnetization on auxiliary nuclei.

These results lower the threshold for using optimal control in solid-state NMR from cluster access to standard workstation hardware. On clusters, the same resources that support a single CG-GRAPE optimization can instead run many independent HADES optimizations in parallel. This is attractive for generating the large datasets needed for machine-learning approaches to pulse design \cite{Veglia_PNASNexus_ESAI}. Finally, because HADES uses only forward propagation and stores no propagators, it can be applied without modification to models in which gradients are unavailable or costly to compute, which may be useful for pulse design in systems undergoing chemical exchange\cite{Lindale_SciAdv_ExchangeSelective}.

\section{Methods}

\subsection{Sample preparation and NMR experiments}
All experiments were performed at a field of 18.8T ($^1$H Larmor frequency of 800 MHz) equipped with Bruker Avance 3 HD console using a 0.7mm H/X/Y ($^{13}$C) triple resonance MAS probe. The adamantane and u-[$^{15}$N, $^{13}$C]-alanine samples were packed into commercial 0.7mm Zirconia rotors. All data processing was performed in a custom python script that perfomed polynomial baseline correction (quadratic) on pre-apodized spectra that were phased such that the cross-polarization reference signal was totally in-phase. For magnetization transfer spectra, the $C_\alpha$ resonance was fit with a complex Voigt lineshape, which allowed for extraction of the individual $\hat{M}_z \rightarrow \hat{C}_x$ and $\hat{M}_z \rightarrow \hat{C}_y$ transfers. When extracting $\tilde{\rho}(\omega_1)$, the low-frequency (less than 5 kHz) region of the FT data was cut to avoid the discontinuity arising from the coil-reciprocity.

\subsection{Optimization settings}
The HADES and SIMPSON (V6)\cite{Nielsen_JMRO_SIMPSONv6} optimizations were run using the same 25-crystallite maps calculated with the SPINFORGE-implementation of the REPULSION \cite{Nielsen_JMR_REPULSION} algorithm. For calculations in both SIMSPON and SPINFORGE, 3 sets of initial rotor angles at $\lbrace0^\circ, 120^\circ, 240^\circ\rbrace$ were used. Identical coil field maps calculated in the SPINFORGE implementation of the Engelke equations \cite{Engelke_CMR_CoilMaps, Tosner_JMR_rfFields} were used. For the HADES algorithm, the mini-batch size was set to 15 iterations, and $\beta_1 = 0.1 ^{1/15}$ to tune the $\beta_1$ parameter to the mini-batch length, $\beta_2 = 0.99$.  Both algorithms were fed random initial guesses for pulse shapes, varying both amplitude and phase. All optimizations were run on a Macbook Pro M4 Max laptop with 64 GB RAM.

The alanine spin system was optimized using the B3LYP/6-31G(d) level of theory in ORCA to obtain the dipolar coupling values, after which an NMR calculation of the chemical shift tensors was calculated on this structure at the B3LYP/6-311G(d,p) level of theory.

\section{Acknowledgements} 
This work was supported by the Deutsche Forschungsgemeinschaft (DFG, Grant Re1435/20-2) and the Helmholtz-Gemeinschaft. J.R.L. acknowledges the support of the Alexander von Humboldt Postdoctoral Fellowship. 

\bibliographystyle{sciencemag}
\bibliography{HADES}

\end{document}